\pdfoutput=1
\documentclass[runningheads]{llncs}

\usepackage{hyperref}
\usepackage{amsmath,amssymb}
\usepackage{wasysym}
\usepackage{enumitem}

\def\setminus{-}
\renewcommand{\emptyset}{\varnothing}
\newcommand{\set}[1]{\{\,#1\,\}}

\AtBeginDocument{\renewcommand{\doi}[1]{\url{https://doi.org/#1}}}

\newcommand{\signature}{\mathcal{F}}
\newcommand{\vars}{\mathcal{V}}
\newcommand{\ter}[2]{\mit{T\!er}(#1,#2)}

\newcommand{\LPO}{\textup{LPO}}
\newcommand{\RPO}{\textup{RPO}}
\newcommand{\SPO}{\textup{SPO}}

\newcommand{\precedence}{\mathbin{\sqsupset}}
\newcommand{\precedenceInComp}{\mathbin{\parallel}}

\newcommand{\lpogt}{\mathbin{\succ_{\mathsf{lpo}}}}
\newcommand{\lpoge}{\mathbin{\succeq_{\mathsf{lpo}}}}
\newcommand{\lpole}{\mathbin{\preceq_{\mathsf{lpo}}}}

\newcommand{\rpogt}{\mathbin{\succ_{\mathsf{rpo}}}}
\newcommand{\rpoge}{\mathbin{\succeq_{\mathsf{rpo}}}}

\newcommand{\OC}{\mathfrak{C}}

\newcommand{\ordgt}{\mathbin{\succ}}
\newcommand{\ordge}{\mathbin{\succeq}}
\newcommand{\lex}{\mathsf{lex}}
\newcommand{\mul}{\mathsf{mul}}
\newcommand{\gtlex}{\mathbin{\succ_{\lex}}}
\newcommand{\gtmul}{\mathbin{\succ_{\mul}}}
\newcommand{\subw}{\mathbin{\hookrightarrow}}
\newcommand{\emb}{\mathrel{\trianglelefteq}}

\newcommand{\frag}[1]{\Sigma_{#1}}
\newcommand{\fragpos}[1]{\Sigma^{+}_{#1}}
\newcommand{\eqsym}{\approx}

\begin{document}

\title{Resolving RTA Open Problem \#24:\\LPO and RPO Constraint Satisfiability are Undecidable for Non-Total Precedences}
\titlerunning{Resolving RTA Open Problem \#24}

\author{J\"{o}rg Endrullis}

\institute{Vrije Universiteit Amsterdam \\
  \email{j.endrullis@vu.nl}
}
\maketitle

\begin{abstract}
  \noindent
  RTA Open Problem~\#24, posed by Jouannaud in 1991,
  asks whether the existential fragment of satisfiability of lexicographic or recursive path-ordering constraints is decidable
  when the precedence on function symbols is \emph{non-total}.
  For \emph{total} precedences this fragment is known to be decidable,
  while the full first-order theory is undecidable.
  We survey the origin of the problem,
  the history of advances towards its solution,
  and explain how it is settled negatively.

\end{abstract}

\section{Introduction}
\label{sec:introduction}

Problem~\#24 of the RTA List of Open Problems~\cite{djk1991} asks:
\begin{quote}
  Is satisfiability of lexicographic/recursive path ordering ($\LPO$/$\RPO$)
  constraints decidable when the precedence is \emph{non-total} (partial)?
\end{quote}
The problem was posed by Jouannaud~\cite{rtaloop}.
In 1991 it was included by Dershowitz, Jouannaud and Klop in their
\emph{Open Problems in Rewriting}~\cite{djk1991}, the inaugural instalment of
what became the \emph{RTA List of Open Problems}~\cite{djk1993,djk1995,dershowitztreinen1998,rtaloop}.

The problem has remained open on the list ever since.
We observe, however, that it has in effect been settled --- in the negative ---
by a 2017 result in the closely related area of the first-order theory of the \emph{subword order}~\cite{hsz2017}.
The bridge that makes this result applicable,
an isomorphism between the lexicographic path order on monadic terms and the subword order on words,
was already observed by Kuske~\cite{kuske2006}.
Combining the two settles the question, yielding
undecidability of $\LPO$ (and hence $\RPO$) constraint satisfiability for non-total precedences.
The purpose of this note is to describe how it settles Problem~\#24,
and to take the occasion to give a brief history of the problem.

The background of the question is the model theory of term algebras enriched with an ordering.
Adding a subterm ordering to the decidable first-order theory of term algebras
makes the full theory undecidable but keeps its \emph{purely existential} fragment decidable~\cite{venkataraman1987}.

The problem arises naturally in \emph{completion}.
The \emph{unfailing} (ordered) variant~\cite{bdh1986,hsiangrusinowitch1987,dershowitzjouannaud1990} of Knuth--Bendix completion
fixes a reduction ordering that is total on ground terms.
It keeps unorientable equations, applying each ground instance in the $\ordgt$-decreasing direction.
A critical pair arises from an \emph{overlap} of two such equations $u \approx v$ and $s \approx t$:
a non-variable subterm of $u$ at a position $p$ unifies with $s$ under a most general unifier $\mu$, giving the peak
\begin{align*}
  v\mu \leftarrow u\mu \rightarrow u\mu[t\mu]_p
\end{align*}
This peak needs to be considered only for those ground instances in which \emph{both of its steps are $\ordgt$-decreasing},
that is, if the ordering constraint
\begin{align*}
  \exists \sigma.\; u\mu\sigma \ordgt v\mu\sigma \;\wedge\; s\mu\sigma \ordgt t\mu\sigma
\end{align*}
is satisfiable.
Ordering constraints arise in the same way in ordered resolution and paramodulation,
where they restrict inferences to maximal literals~\cite{kkr1990,nieuwenhuisrubio1995}.
Non-total precedences arise naturally when the precedence is not fixed in advance
but extended during a run, so that constraints have to be solved for the partial
precedence constructed so far; Rubio's AC-compatible $\RPO$~\cite{rubio2002}, for
instance, is designed for such incremental use in completion.

For the recursive and lexicographic path orderings used by many automated completion
and equational-reasoning tools~\cite{waldmeister,eprover,spass,prover9,slothrop,mkbtt,kbcv},
Comon~\cite{comon1990} establishes decidability of this satisfiability for a \emph{total} precedence
and leaves the \emph{non-total} case open.

\section{Preliminaries}
\label{sec:preliminaries}

\paragraph{Terms.}
A \emph{signature} $\signature$ is a set of function symbols,
each equipped with a fixed \emph{arity} $n \in \mathbb{N}$;
symbols of arity $0$ are called \emph{constants}, and symbols of arity $1$ \emph{unary}.
A signature is \emph{monadic} if all its symbols have arity at most $1$.
Let $\vars$ be a countably infinite set of \emph{variables}, disjoint from $\signature$.
The set $\ter{\signature}{\vars}$ of \emph{terms} is the smallest set that contains $\vars$
and contains $f(t_1,\dots,t_n)$ whenever $f \in \signature$ has arity $n$ and $t_1,\dots,t_n \in \ter{\signature}{\vars}$.
For a constant $c$ we write $c$ for $c()$.
The terms without variables are the \emph{ground terms}; they form the set $\ter{\signature}{\emptyset}$.
The \emph{root symbol} of $f(t_1,\dots,t_n)$ is $f$, and $t_1,\dots,t_n$ are its \emph{arguments}.
The \emph{subterms} of a term $t$ are $t$ itself and the subterms of its arguments;
a subterm of $t$ other than $t$ is \emph{proper}.
Positions in a term are sequences of positive integers, as usual;
$t|_p$ denotes the subterm of $t$ at position $p$,
and $t[s]_p$ the result of replacing it by $s$.
A \emph{context} $C[\,]$ is a term with a single occurrence of a hole $\Box$,
and $C[t]$ is the result of replacing the hole by $t$.
A \emph{substitution} is a map $\sigma \colon \vars \to \ter{\signature}{\vars}$;
the term $t\sigma$ is obtained from $t$ by replacing every variable $x$ by $\sigma(x)$.
A substitution is \emph{ground} if $\sigma(x) \in \ter{\signature}{\emptyset}$ for all variables $x$.

\paragraph{Orders.}
A \emph{strict order} $\ordgt$ on a set is an irreflexive and transitive relation;
we write $\ordge$ for its reflexive closure ${\ordgt} \cup {=}$.
Elements $a, b$ are \emph{comparable} if $a \ordge b$ or $b \ordge a$, and \emph{incomparable} otherwise.
The order is \emph{total} if any two elements are comparable,
and \emph{well-founded} if there is no infinite descending chain $a_1 \ordgt a_2 \ordgt \cdots$.
A \emph{precedence} is a strict order $\precedence$ on the signature $\signature$;
we write $f \precedenceInComp g$ if $f$ and $g$ are incomparable.
In the \emph{empty} precedence, all distinct symbols are incomparable.
A strict order $\ordgt$ on $\ter{\signature}{\vars}$ is a \emph{simplification ordering}
if it is \emph{monotonic} ($s \ordgt t$ implies $C[s] \ordgt C[t]$ for every context $C$),
\emph{stable} ($s \ordgt t$ implies $s\sigma \ordgt t\sigma$ for every substitution $\sigma$),
and has the \emph{subterm property} ($t \ordgt s$ for every proper subterm $s$ of $t$).

A strict order $\ordgt$ is lifted to tuples and to finite multisets as follows.
The \emph{lexicographic extension} $\gtlex$ compares tuples of equal length:
$(s_1,\dots,s_n) \gtlex (t_1,\dots,t_n)$ if there is an $i$ such that
$s_j = t_j$ for all $j < i$, and $s_i \ordgt t_i$.
The \emph{multiset extension} $\gtmul$ of Dershowitz and Manna~\cite{dershowitzmanna1979}
is defined by $M \gtmul N$ if $M \neq N$ and
for every $y \in N \setminus M$ there is an $x \in M \setminus N$ with $x \ordgt y$,
where $\setminus$ denotes multiset difference.
Both extensions are strict orders, and $\gtmul$ is well-founded if $\ordgt$ is.

\paragraph{Words.}
For a finite alphabet $A$, the set of finite words over $A$ is $A^*$,
the empty word is $\varepsilon$, and $uv$ denotes the concatenation of words $u$ and $v$.
A word $u$ is a \emph{subword} (scattered subsequence) of $v$, written $u \subw v$,
if $u = a_1 \cdots a_n$ and $v = v_0\, a_1\, v_1 \cdots a_n\, v_n$ for some letters $a_i \in A$ and words $v_0,\dots,v_n$;
in other words, $u$ is obtained from $v$ by deleting letters.
The \emph{subword order} $\subw$ is a partial order on $A^*$.

\section{Path Orderings: LPO and RPO}
\label{sec:orderings}

The \emph{recursive path ordering} (RPO) goes back to the \emph{path of subterms} ordering of Plaisted~\cite{plaisted1978}.
Dershowitz~\cite{dershowitz1982} showed that, for total precedences, it coincides with his much simpler recursive definition,
which also allows partial precedences and comes with a short well-foundedness proof
via Kruskal's Tree Theorem in the framework of simplification orderings.
The \emph{lexicographic path ordering} (LPO) was introduced shortly afterwards by Kamin and L\'evy,
in an unpublished note~\cite{kaminlevy1980}.

Both $\LPO$ and $\RPO$ are \emph{path orderings}:
they compare two terms by their root symbols under a precedence and then recursively by their arguments,
as a multiset for $\RPO$ and lexicographically for $\LPO$.

\begin{definition}[Lexicographic path ordering]
  \label{def:lpo}
  Let $\precedence$ be a precedence on $\signature$. The order $\lpogt$ is defined on
  terms in $\ter{\signature}{\vars}$ so that $s = f(s_1,\dots,s_m) \lpogt t$ holds iff
  at least one of:
  \begin{enumerate}[label=\textup{(LPO\arabic*)}, ref=\textup{(LPO\arabic*)}, leftmargin=1.5cm]
    \item\label{lpo:sub} $s_i \lpoge t$ for some $i \in \set{1,\ldots,m}$, or
    \item\label{lpo:prec} $t = g(t_1,\dots,t_n)$ with $f \precedence g$, and $s \lpogt t_j$
          for every $j$, or
    \item\label{lpo:lex} $t = f(t_1,\dots,t_n)$, $s \lpogt t_j$ for every
          $j$, and $(s_1,\dots,s_m) \gtlex (t_1,\dots,t_n)$.
  \end{enumerate}
  where $\lpoge$ is $\lpogt \cup {=}$ and $\gtlex$ is the lexicographic extension of $\lpogt$.
\end{definition}

\begin{example}
  \label{ex:lpo}
  Consider a binary symbol $f$, a unary symbol $g$ and a constant $a$.
  \begin{enumerate}[label=\textup{(\alph*)}, ref=\textup{(\alph*)}]
    \item
      By~\ref{lpo:sub}, we have $g(a) \lpogt a$, since the argument $a$ equals the right-hand side.
      Likewise $f(g(a),a) \lpogt g(a)$.
    \item
      Let $g \precedence f$.
      Then $g(a) \lpogt f(a,a)$ by~\ref{lpo:prec},
      since $g(a) \lpogt a$ holds for both arguments of $f(a,a)$.
      If $f$ and $g$ are incomparable, then $g(a)$ and $f(a,a)$ are incomparable.
    \item
      By~\ref{lpo:lex}, we have $f(g(a),a) \lpogt f(a,g(a))$ for every precedence.
      Indeed, $(g(a),a) \gtlex (a,g(a))$ since $g(a) \lpogt a$,
      and $f(g(a),a)$ is greater than $a$ and $g(a)$ by~\ref{lpo:sub}.
  \end{enumerate}
\end{example}

\noindent
The precedence enters only in~\ref{lpo:prec}.
With a \emph{total} $\precedence$, the root symbols are always comparable, we always have $f \precedence g$, $g \precedence f$ or $g = f$.
With a \emph{partial} $\precedence$, the root symbols may also be \emph{incomparable} ($f \precedenceInComp g$);
then the clause~\ref{lpo:prec} is not applicable.
This small difference underpins all of Problem \#24.

The \emph{recursive path ordering} ($\RPO$) is obtained from Definition~\ref{def:lpo}
by replacing, in clause~\ref{lpo:lex},
the lexicographic comparison of the argument tuples by the multiset extension $\gtmul$ of $\rpogt$,
applied to the multisets of arguments.
Then terms with the same root are compared by the multiset of their arguments rather than left-to-right.

For the problem at hand we only need the special case of an \emph{empty} precedence
over a \emph{monadic} signature (unary function symbols and constants).
There every function symbol has at most one argument, and consequently the lexicographic and multiset comparisons coincide.
In this setting, $\LPO$ and $\RPO$ are the same ordering,
and the undecidability we establish for $\LPO$ holds verbatim for $\RPO$.
\medskip

\noindent
\textbf{Iterative Path Orders.}
Bergstra and Klop~\cite{bergstraklop1985} give an alternative definition of $\RPO$ by means of rewriting itself
(see also~\cite{klop1992}).
An auxiliary term rewriting system uses a marker on function symbols,
which signals that the marked term is to be made smaller,
and its rules describe how a marked term may be replaced by smaller terms;
the ordering is then obtained as the transitive closure of the rewrite relation.
Klop, van Oostrom and de Vrijer~\cite{kvodv2006} develop this approach for $\LPO$:
they show that the resulting \emph{iterative lexicographic path order} coincides with $\LPO$,
and give a direct proof of its well-foundedness,
based on a proof technique of Buchholz~\cite{buchholz1995}.
Kop and van Raamsdonk~\cite{kopraamsdonk2008} carry the approach over to the higher-order $\RPO$ discussed below.
These iterative variants thus do not extend the path orders,
but define them in an elegant way via rewriting itself.
In the same spirit, Endrullis, Klop and Overbeek~\cite{eko2021} present such definitions as \emph{star games},
yielding, for instance, a direct termination proof of the Hydra battle without the use of ordinals.
\medskip

\noindent
\textbf{Extensions.}
$\LPO$ and $\RPO$ have become among the most widely used termination methods,
and this success has prompted a wealth of extensions in many directions; we mention a few.

Already Kamin and L\'evy~\cite{kaminlevy1980} equip each function symbol with a \emph{status}
that determines whether its arguments are compared as a multiset or lexicographically,
thereby unifying $\RPO$ and $\LPO$ in a single ordering.
The notion of status was developed further, and named, by Lescanne~\cite{lescanne1984,lescanne1990}
for the recursive decomposition ordering of Jouannaud, Lescanne and Reinig~\cite{jlr1982}.

In their \emph{semantic path ordering} ($\SPO$),
Kamin and L\'evy~\cite{kaminlevy1980} replace the precedence on the signature by a well-founded quasi-order on terms.
Dershowitz and Hoot~\cite{dershowitzhoot1995} extend it into a single scheme subsuming $\LPO$, $\RPO$ and $\SPO$.
The $\SPO$ is well-founded but not monotonic (and thus not a reduction order).
Borralleras, Ferreira and Rubio~\cite{borralleras2000} give a condition on the
underlying quasi-order that makes it monotonic; the resulting ordering subsumes the
standard path orderings and interpretation orderings, and captures the
dependency-pair method~\cite{artsgiesl2000,giesl2006dp}.
Yamada, Kusakari and Sakabe~\cite{yamada2015} parameterise the recursion by a weight algebra in their \emph{weighted path order},
subsuming both the Knuth--Bendix order~\cite{knuthbendix1970} and $\LPO$/$\RPO$;
Saito and Hirokawa~\cite{saitohirokawa2023} show that it can be obtained as an instance of the semantic path order.

Orienting rewriting \emph{modulo} equations goes back to Bachmair and Plaisted's
associative path ordering for AC-rewriting~\cite{bachmairplaisted1985}. Rubio and
Nieuwenhuis~\cite{rubionieuwenhuis1995} made $\RPO$ itself AC-compatible,
keeping it total and monotonic on AC-congruence classes.
Kapur and Sivakumar~\cite{kapursivakumar1997} gave a path ordering total on ground AC-terms.
Rubio~\cite{rubio2002} introduced the first fully syntactic AC-$\RPO$,
defined uniformly for ground and non-ground terms, with partial precedences and usable incrementally in completion.
Borralleras and Rubio~\cite{borrallerasrubio2003} carried the AC-compatible
construction over to the semantic path ordering.

Jouannaud and Rubio~\cite{jouannaudrubio1999,jouannaudrubio2007} lift the ordering to
simply-typed $\lambda$-terms as the \emph{higher-order} $\RPO$, proving termination of
higher-order rewrite systems, which Blanqui, Jouannaud and Rubio~\cite{blanqui2015}
later streamline through the computability-closure technique into the \emph{computability
path ordering}.

\section{The Problem}
\label{sec:problem}

An \emph{ordering constraint} is a Boolean combination of literals of the form
$s \ordgt t$, $s \ordge t$, $s \eqsym t$ where $s,t$ are terms.
To be precise, the set of ordering constraints is generated by the following grammar
\begin{align*}
  \OC ::= \OC \vee \OC \mid \OC \wedge \OC \mid \neg \OC \mid s \ordgt t \mid s \ordge t \mid s \eqsym t
  \quad\quad s,t \in \ter{\signature}{\vars}
\end{align*}
Such an ordering constraint is \emph{satisfiable} if some ground substitution makes it true under the induced order.

Problem~\#24 of the RTA List of Open Problems~\cite{djk1991} asks:
\begin{quote}
  Is satisfiability of $\LPO$ or $\RPO$ ordering constraints decidable when the
  precedence is \emph{non-total} (partial)?
\end{quote}
\begin{example}
  \label{ex:constraints}
  Consider $\LPO$ for unary symbols $f$, $g$ and a constant $a$,
  with the empty precedence, so that $f$ and $g$ are incomparable.
  \begin{enumerate}[label=\textup{(\alph*)}, ref=\textup{(\alph*)}]
    \item\label{ex:c:a}
      The constraint $f(x) \lpogt g(a)$ is satisfiable: take $x \mapsto g(a)$.
    \item\label{ex:c:b}
      The constraint $f(x) \lpogt g(x)$ is unsatisfiable:
      as $f$ and $g$ are distinct and incomparable, only~\ref{lpo:sub} could yield $f(t) \lpogt g(t)$
      for a term $t \in \ter{\signature}{\emptyset}$,
      which would require $t \lpoge g(t)$, contradicting $g(t) \lpogt t$.
      For a precedence with $f \precedence g$, it would be satisfiable.
    \item\label{ex:c:c}
      The constraint $\neg(f(x) \lpogt x)$ is unsatisfiable,
      since every $t \in \ter{\signature}{\emptyset}$ satisfies $f(t) \lpogt t$ by~\ref{lpo:sub}.
  \end{enumerate}
\end{example}

\noindent
The question can be phrased in first-order logic.
Consider formulas built from ordering constraints with the quantifiers $\exists$ and $\forall$,
where variables range over $\ter{\signature}{\emptyset}$.

\begin{example}
  \label{ex:sentences}
  In the setting of Example~\ref{ex:constraints}:
  \begin{enumerate}[label=\textup{(\alph*)}]
    \item
      The sentence $\exists x.\; f(x) \lpogt g(a)$ is true, as witnessed by $x = g(a)$.
    \item
      The sentence $\exists x.\; f(x) \lpogt g(x)$ is false,
      since the constraint $f(x) \lpogt g(x)$ is unsatisfiable.
    \item
      The sentence $\forall x.\; f(x) \lpogt x$ is true,
      since the constraint $\neg(f(x) \lpogt x)$ is unsatisfiable.
  \end{enumerate}
\end{example}

\noindent
Consider an ordering such as $\lpogt$ or $\rpogt$, for a fixed signature and precedence.
The sentences built from ordering constraints with quantifiers over $\ter{\signature}{\emptyset}$
that are true for this ordering form its \emph{first-order theory}.
A set of sentences is \emph{decidable} if some algorithm decides which of them are true.

An ordering constraint $C$ with variables $x_1,\dots,x_n$ is satisfiable
if and only if the sentence $\exists x_1 \cdots \exists x_n.\, C$ is true.
Sentences of this form, existential quantifiers followed by an ordering constraint,
make up the \emph{existential fragment}, denoted $\frag{1}$.
Problem~\#24 thus asks whether the $\frag{1}$ fragment is decidable for non-total precedences.
Note that satisfiability is always semi-decidable for a finite signature:
since $\lpogt$ and $\rpogt$ are decidable on $\ter{\signature}{\emptyset}$,
one can enumerate all ground substitutions and check each of them.
The question is thus whether \emph{un}satisfiability is semi-decidable as well.

Larger fragments allow alternations between blocks of quantifiers.
Writing $\vec{x}$ for a block $x_1,\dots,x_k$ of variables
and $C$ for an ordering constraint,
the fragments that occur in this paper are the following:
\begin{itemize}
  \item $\fragpos{1}$, the \emph{positive existential} fragment:
        sentences $\exists \vec{x}.\, C$ where $C$ contains no negation,
        that is, $C$ is built from literals using only $\wedge$ and $\vee$;
  \item $\frag{1}$, the \emph{existential} fragment: sentences $\exists \vec{x}.\, C$;
  \item $\frag{2}$: sentences $\exists \vec{x}\, \forall \vec{y}.\, C$;
  \item $\frag{3}$: sentences $\exists \vec{x}\, \forall \vec{y}\, \exists \vec{z}.\, C$;
  \item $\frag{4}$: sentences $\exists \vec{x}\, \forall \vec{y}\, \exists \vec{z}\, \forall \vec{u}.\, C$.
\end{itemize}
In each case, every block of quantifiers may be empty.
The \emph{full} first-order theory comprises all sentences,
with arbitrarily many alternations of quantifier blocks.

\begin{example}
  \label{ex:sigma2}
  The sentence $\exists x\, \forall y.\; x \ordge y$ is a $\frag{2}$ sentence;
  it states that $\ter{\signature}{\emptyset}$ has a greatest element.
\end{example}

\noindent
Since blocks may be empty, every $\frag{n}$ sentence is also a $\frag{n+1}$ sentence.
Hence, if a fragment is decidable, then so are all smaller ones,
and if a fragment is undecidable, then so are all larger ones.\footnote{%
  These fragments of the first-order theory must not be confused with the classes of the arithmetical hierarchy,
  which classify the degree of undecidability of decision problems;
  see, for instance,~\cite{egsz2011} for problems in rewriting.
}

\section{From Decidable to Undecidable: The Advances}
\label{sec:advances}

Table~\ref{tab:overview} summarises the results discussed in this section.

\begin{table}[ht]
  \centering
  \caption{Overview of the results on the first-order theory of path orderings discussed in this paper; $\fragpos{1}$ denotes the positive existential fragment.}
  \label{tab:overview}
  \footnotesize
  \setlength{\tabcolsep}{2.3pt}
  \begin{tabular}{@{}llllll@{}}
    \hline
    Reference & Ordering & Precedence & Signature & Frag. & Result \\
    \hline
    Comon 1990~\cite{comon1990} & $\LPO$ & total & any & $\frag{1}$ & decidable \\
    Jouannaud--Okada 1991~\cite{jouannaudokada1991} & $\RPO$ & total & any & $\frag{1}$ & decidable \\
    Treinen 1992~\cite{treinen1992} & $\LPO$ & non-total & --- & $\frag{4}$ & undecidable \\
    Nieuwenhuis 1993~\cite{nieuwenhuis1993} & $\LPO$ & total & any & $\frag{1}$ & \textup{NP}-complete \\
    Boudet--Comon 1993~\cite{boudetcomon1993} & embedding & --- & any & $\fragpos{1}$ & decidable \\
    Comon--Treinen 1994~\cite{comontreinen1994} & $\LPO$ & non-total & monadic & $\frag{4}$ & undecidable \\
    Comon--Treinen 1997~\cite{comontreinen1997} & $\LPO$ & both & with binary & $\frag{2}$ & undecidable \\
    Narendran et al. 1998~\cite{nrv1998} & $\RPO$ & total & any & $\frag{1}$ & \textup{NP}-complete \\
    \begin{tabular}[t]{@{}l@{}}Narendran--\\ Rusinowitch 2000~\cite{narendranrusinowitch2000}\end{tabular} & $\RPO$ & total & monadic & full & decidable \\
    Kuske 2006~\cite{kuske2006} & $\LPO$ & non-total & monadic & $\frag{2}$ & undecidable \\
    \hline
    Section~\ref{sec:resolution} & $\LPO$, $\RPO$ & non-total & monadic & $\frag{1}$ & undecidable \\
    \hline
  \end{tabular}
\end{table}

\paragraph{Comon (1990).}
Comon~\cite{comon1990,comon1990ijfcs} shows that satisfiability of $\LPO$ ordering constraints,
that is, the $\frag{1}$ fragment of the first-order theory of $\lpogt$,
is decidable if the precedence is total.
For a total precedence, any two distinct terms in $\ter{\signature}{\emptyset}$ are comparable with respect to $\lpogt$.
Consequently, a negated literal $\neg(s \lpogt t)$ can be replaced by $t \lpogt s \vee s \eqsym t$.
Moreover, every solution linearly orders the instances of the terms occurring in the constraint,
so it suffices to check each of the finitely many candidate orders separately.
For a non-total precedence both arguments fail.

\paragraph{Jouannaud and Okada (1991).}
Jouannaud and Okada~\cite{jouannaudokada1991} extend Comon's result,
decidability of the $\frag{1}$ fragment, to $\RPO$,
also allowing symbols whose arguments are compared lexicographically,
again for a total precedence.
Their procedure likewise depends on totality.
It also checks all candidate linear orders of the terms in the constraint,
and uses that $\rpogt$ is then a well-order on $\ter{\signature}{\emptyset}$ (up to permutation of arguments),
so that its elements can be treated as ordinals, with successors and limits.

\paragraph{Nieuwenhuis (1993); Narendran, Rusinowitch and Verma (1998).}
The complexity of the total case was settled subsequently.
Nieuwenhuis~\cite{nieuwenhuis1993} shows that satisfiability of $\LPO$ ordering constraints,
the $\frag{1}$ fragment, is \textup{NP}-complete for a total precedence.
Hardness follows by a direct encoding of propositional satisfiability,
reading a literal $x \lpogt a$, for a fixed constant $a$, as a Boolean variable.
For membership in \textup{NP}, one guesses one of the candidate linear orders
and checks in polynomial time that it is satisfiable and implies the constraint.
Narendran, Rusinowitch and Verma~\cite{nrv1998} establish membership in \textup{NP}
of the $\frag{1}$ fragment for $\RPO$.
This required a new argument:
Nieuwenhuis's proof relies on a property of $\LPO$ that fails for $\RPO$,
and the procedure of Jouannaud and Okada may construct large terms.
Hence, for total precedences, satisfiability of $\LPO$ and $\RPO$ ordering constraints is \textup{NP}-complete.

\paragraph{Treinen (1992).}
Treinen~\cite{treinen1992} develops a general method for proving first-order theories undecidable
by reducing Post's Correspondence Problem to them.
As one of his applications, he establishes undecidability of the $\frag{4}$ fragment
of the first-order theory of $\lpogt$ for non-total precedences.
His proof does not carry over to the smaller fragments $\frag{1}$, $\frag{2}$ and $\frag{3}$.

\paragraph{Boudet and Comon (1993).}
Whereas Treinen's result concerns a large fragment,
Boudet and Comon~\cite{boudetcomon1993} approach the open cases from below.
They obtain the first \emph{decidability} result for an ordering that is not total,
for a fragment that is even smaller than $\frag{1}$.
They consider the \emph{homeomorphic tree embedding} $\emb$:
$s \emb t$ holds if $s$ can be obtained from $t$ by repeatedly replacing
a subterm $f(t_1,\dots,t_n)$ by one of its arguments $t_i$.
If $s \emb t$, then $t \lpoge s$ and $t \rpoge s$ for every precedence.
For the empty precedence on a monadic signature,
the setting of Section~\ref{sec:orderings}, $\LPO$ and $\RPO$ coincide with the embedding,
so on such signatures their result concerns a non-total precedence.
On signatures with a symbol of arity at least~$2$,
the embedding is strictly contained in $\LPO$ and in $\RPO$, even for the empty precedence.\footnote{%
  For a binary $f$, a unary $g$ and constants $a,b$, the empty precedence gives
  $f(g(a),a) \lpogt f(a,f(a,a))$ and $f(g(b),a) \rpogt f(a,b)$,
  but in neither case is the right-hand term embedded in the left-hand one.}
Boudet and Comon show that the \emph{positive} existential fragment $\fragpos{1}$ of the theory of $\emb$ is decidable:
it is decidable whether a constraint built from literals $s \emb t$ and $s \eqsym t$
using only conjunction and disjunction is satisfiable.
Since the embedding is not total, their techniques differ from those of Comon and of Jouannaud and Okada.
The full $\frag{1}$ fragment, with negation, is left open.

\paragraph{Comon and Treinen (1994, 1997).}
Comon and Treinen~\cite{comontreinen1994,comontreinen1997} lower Treinen's bound to the $\frag{2}$ fragment.
They show that the $\frag{2}$ fragment of the first-order theory of $\lpogt$ is undecidable
for every signature that contains a constant, a binary and a unary symbol
satisfying mild conditions on the precedence.
The result holds for total as well as non-total precedences.
In particular, it settles the first-order theory of $\LPO$ for total precedences,
which Comon had left open.
Their method does not apply directly to $\RPO$.
For non-total precedences and such signatures,
the $\frag{1}$ fragment, that is, Problem~\#24, was now the only open case.
For monadic signatures, which lack the binary symbol, they use a different reduction~\cite{comontreinen1994}.
Reading words as monadic terms, so that prefixing a word with a letter is the application of a unary symbol,
they show that the first-order theory of the subword order with these prefixing functions is undecidable.
As Kuske~\cite{kuske2006} notes, this yields undecidability of the $\frag{4}$ fragment
for every monadic signature with at least three unary symbols and a single constant,
for a suitable non-total precedence.

\paragraph{Narendran and Rusinowitch (2000).}
For total precedences, the binary symbol in the result of Comon and Treinen is essential:
Narendran and Rusinowitch~\cite{narendranrusinowitch2000} show that
for monadic signatures and total precedences, even the full first-order theory of $\RPO$ is decidable.
On monadic signatures, $\LPO$ and $\RPO$ coincide, so the same holds for $\LPO$.

\paragraph{Kuske (2006).}
Kuske~\cite{kuske2006} studies first-order theories of orders on words,
among them the subword order $\subw$ (see Section~\ref{sec:preliminaries}).
He records the following folklore observation.
Read the letters as mutually incomparable unary symbols, add a single constant $\bot$,
and represent a word $u = a_1 \cdots a_n$ by the term $\overline{u} = a_1(\cdots a_n(\bot)\cdots)$.
Then $u \subw v$ if and only if $\overline{v} \lpoge \overline{u}$.
This is the setting of Section~\ref{sec:orderings}, in which $\LPO$ and $\RPO$ coincide.
Kuske improves the monadic result of Comon and Treinen to the $\frag{2}$ fragment and two unary symbols:
for every monadic signature with at least two unary symbols and a single constant,
there is a non-total precedence for which the $\frag{2}$ fragment is undecidable.
Together with the result of Narendran and Rusinowitch,
this makes totality of the precedence the dividing line on monadic signatures:
the full theory is decidable for total precedences,
whereas already the $\frag{2}$ fragment is undecidable for some non-total ones.
The $\frag{1}$ theory of the pure subword order, without prefixing functions, is decidable,
since every finite partial order embeds into it.
Its formulas, however, contain only variables,
whereas ordering constraints may contain arbitrary terms;
an undecidability proof for Problem~\#24 therefore has to exploit the terms in the constraints.

\section{Resolution of Problem \#24}
\label{sec:resolution}

In this section we show that Problem~\#24 has a negative answer:
there is a fixed signature with a non-total precedence
for which satisfiability of $\LPO$ and $\RPO$ ordering constraints is undecidable.
The argument combines three ingredients.
First, on a monadic signature with the empty precedence,
$\LPO$ is the subword order on words in disguise (Lemma~\ref{lem:subword}).
Second, Halfon, Schnoebelen and Zetzsche~\cite{hsz2017} showed that
the $\frag{1}$ theory of the subword order with constants is undecidable.
Third, we translate $\frag{1}$ sentences about the subword order
into $\LPO$ ordering constraints, preserving satisfiability.

\paragraph{Words as Terms.}
It is well known that string rewriting systems can be viewed as term rewriting systems~\cite{terese2003}:
the letters are interpreted as unary function symbols,
and a word $a_1 a_2 \cdots a_n$ as the term $a_1(a_2(\cdots a_n(x)\cdots))$ with a variable~$x$.
With a constant $\bot$ in place of $x$, words correspond to terms without variables.

Let $A$ be a finite alphabet,
and let $\signature_A = A \cup \{\bot\}$ be the monadic signature
in which every letter $a \in A$ is a unary symbol and $\bot$ is the only constant.
Every word $u \in A^*$ is represented by the term $\overline{u} \in \ter{\signature_A}{\emptyset}$ defined by
\begin{align*}
  \overline{\varepsilon} &= \bot & \overline{a u} &= a(\overline{u}) \;.
\end{align*}
Since every term in $\ter{\signature_A}{\emptyset}$ has this form,
$u \mapsto \overline{u}$ is a bijection between $A^*$ and $\ter{\signature_A}{\emptyset}$.
We equip $\signature_A$ with the empty precedence.\footnote{
  Kuske~\cite{kuske2006} additionally places $\bot$ below all letters in the precedence.
  Since $\bot$ is the only constant, this does not change the ordering.
}
As explained in Section~\ref{sec:orderings}, $\LPO$ and $\RPO$ coincide on $\signature_A$.

\begin{lemma}[folklore, see~\cite{kuske2006}]
  \label{lem:subword}
  For all words $u, v \in A^*$, we have $u \subw v$ if and only if $\overline{v} \lpoge \overline{u}$.
  Hence $u \mapsto \overline{u}$ is an isomorphism from $(A^*, \subw)$ to $(\ter{\signature_A}{\emptyset}, \lpole)$,
  which maps prefixing with $a$ to the symbol $a$.
\end{lemma}

\begin{proof}
  We show that $\overline{v} \lpogt \overline{u}$ if and only if
  $u$ is a \emph{proper} subword of $v$, that is, $u \subw v$ and $u \neq v$;
  the lemma follows since $u \mapsto \overline{u}$ is injective.
  As the precedence is empty and every symbol has at most one argument,
  Definition~\ref{def:lpo} simplifies on $\ter{\signature_A}{\emptyset}$ as follows:
  $\bot \lpogt t$ holds for no $t$, and
  $a(s) \lpogt t$ holds if and only if
  $s \lpoge t$ by~\ref{lpo:sub}, or
  $t = a(t')$ with $s \lpogt t'$ by~\ref{lpo:lex}.
  (The side condition $a(s) \lpogt t'$ of~\ref{lpo:lex} follows from $s \lpogt t'$ by~\ref{lpo:sub}.)
  Proper subwords satisfy the same recursion:
  $\varepsilon$ has no proper subword, and
  $u$ is a proper subword of $a v$ if and only if
  $u \subw v$, or $u = a u'$ for a proper subword $u'$ of $v$,
  depending on whether an embedding of $u$ into $a v$ uses the first letter of $a v$.
  The claim follows by induction on the length of $u v$.
\end{proof}

\paragraph{The Reduction.}
Consider the first-order logic of $(A^*, \subw)$ in which every word may occur as a constant.

\begin{theorem}[Halfon, Schnoebelen and Zetzsche~\cite{hsz2017}]
  \label{thm:hsz}
  If $A$ contains at least two letters,
  then it is undecidable whether a $\frag{1}$ sentence of this logic is true in $(A^*, \subw)$.
\end{theorem}

\begin{theorem}
  \label{thm:main}
  For $A = \{a, b\}$ and the empty precedence on $\signature_A$,
  satisfiability of $\LPO$ ordering constraints is undecidable.
  The same holds for $\RPO$.
\end{theorem}

\begin{proof}
  Let $\exists \vec{x}.\, \varphi$ be a $\frag{1}$ sentence,
  where $\varphi$ is a Boolean combination of atoms $s \subw t$ and $s = t$,
  each of $s, t$ being a variable or a word.
  Let $C$ be the ordering constraint obtained from $\varphi$ by replacing
  every word $w$ by $\overline{w}$,
  every atom $s \subw t$ by $t \lpoge s$,
  and every atom $s = t$ by $s \eqsym t$.
  By Lemma~\ref{lem:subword}, an assignment of words $u_i$ to the variables $x_i$ satisfies $\varphi$
  if and only if the ground substitution $x_i \mapsto \overline{u_i}$ satisfies $C$;
  as $u \mapsto \overline{u}$ is a bijection, $\exists \vec{x}.\, \varphi$ is true if and only if $C$ is satisfiable.
  Undecidability follows from Theorem~\ref{thm:hsz},
  and carries over to $\RPO$ since $\LPO$ and $\RPO$ coincide on $\signature_A$.
\end{proof}

\noindent
Since $a$ and $b$ are incomparable, the precedence is non-total,
so Theorem~\ref{thm:main} answers Problem~\#24 negatively.
The constraints in the proof are moreover very simple:
they are Boolean combinations of literals $s \lpoge t$ and $s \eqsym t$
where each of $s, t$ is a variable or a ground term.
Negation, however, is essential:
on $\signature_A$ the relation $\lpoge$ is the converse of the embedding $\emb$,
so by the result of Boudet and Comon~\cite{boudetcomon1993}
satisfiability is decidable for constraints built from such literals using only conjunction and disjunction.
In this sense, Theorem~\ref{thm:main} is sharp.

\subsubsection*{Acknowledgements.}
We used an AI-assisted literature search with Claude (Anthropic).
It located the folklore observation, recorded by Kuske~\cite{kuske2006},
that $\LPO$ on monadic terms is isomorphic to the subword order,
and found that the existential theory of the subword order with constants
has meanwhile been shown undecidable by Halfon, Schnoebelen and Zetzsche~\cite{hsz2017}.
Claude also helped us edit and polish the language of this paper.

\bibliographystyle{splncs04}
\bibliography{main}

\end{document}